 \documentclass[final,5p,times,twocolumn]{elsarticle}

\usepackage{amssymb}
\usepackage{lipsum}
\usepackage{physics}
\usepackage{tensor}
\usepackage{booktabs}
\usepackage{xcolor}
\usepackage{hyperref}
\definecolor{linkblue}{rgb}{0.0,0.25,0.65}
\hypersetup{colorlinks=true, linkcolor=linkblue, citecolor=linkblue, urlcolor=linkblue}
\newcommand{\Fc}{\mathcal{F}}
\newcommand{\Ec}{\mathcal{E}}
\newcommand{\Oc}{\mathcal{O}}
\newcommand{\Tc}{\mathcal{T}}

\journal{Physics Letters B}

\begin{document}

\begin{frontmatter}

%% Title, authors and addresses

%% use the tnoteref command within \title for footnotes;
%% use the tnotetext command for theassociated footnote;
%% use the fnref command within \author or \affiliation for footnotes;
%% use the fntext command for theassociated footnote;
%% use the corref command within \author for corresponding author footnotes;
%% use the cortext command for theassociated footnote;
%% use the ead command for the email address,
%% and the form \ead[url] for the home page:
%% \title{Title\tnoteref{label1}}
%% \tnotetext[label1]{}
%% \author{Name\corref{cor1}\fnref{label2}}
%% \ead{email address}
%% \ead[url]{home page}
%% \fntext[label2]{}
%% \cortext[cor1]{}
%% \affiliation{organization={},
%%            addressline={}, 
%%            city={},
%%            postcode={}, 
%%            state={},
%%            country={}}
%% \fntext[label3]{}

\title{Comparison of Kalb--Ramond and field theory simulations for global strings}

%% use optional labels to link authors explicitly to addresses:
%% \author[label1,label2]{}
%% \affiliation[label1]{organization={},
%%             addressline={},
%%             city={},
%%             postcode={},
%%             state={},
%%             country={}}
%%
%% \affiliation[label2]{organization={},
%%             addressline={},
%%             city={},
%%             postcode={},
%%             state={},
%%             country={}}

\author[first]{Richard A. Battye}
\author[second]{Lasse Gerblich\corref{cor1}}
\ead{lg708@cam.ac.uk}
\cortext[cor1]{Corresponding author}
\author[first]{Oleksandr Shelestiuk}
\author[second]{E. Paul S. Shellard}

\affiliation[first]{organization={Jodrell Bank Centre for Astrophysics, Department of Physics and Astronomy, University of Manchester},%Department and Organization
            city={Manchester},
            country={United Kingdom}}

\affiliation[second]{organization={Centre for Theoretical Cosmology, Department of Applied Mathematics and Theoretical Physics,
University of Cambridge},%Department and Organization
            city={Cambridge},
            country={United Kingdom}}

\begin{abstract}
The Kalb--Ramond action is a well-established effective description for global cosmic strings, but exactly how well it actually reproduces the dynamics of the underlying field theory has remained unclear. In this letter, we present a new numerical implementation to model the dynamics of Kalb--Ramond strings, including the effect of the long-range backreaction of the string onto itself for loops with arbitrary shapes. This implementation is then applied to a selection of three-dimensional loop solutions, both circular and non-symmetric, and the results are compared against matching field theory simulations with high precision initial conditions. In regimes where we would expect close agreement between the two formalisms, we do indeed find that the Kalb--Ramond action provides an excellent effective description of global string dynamics. 
\end{abstract}

% %Graphical abstract
% \begin{graphicalabstract}
% \includegraphics{grabs}
% \end{graphicalabstract}

%%Research highlights
%\begin{highlights}
%\item Research highlight 1
%\item Research highlight 2
%\end{highlights}

\begin{keyword}
%% keywords here, in the form: keyword \sep keyword, up to a maximum of 6 keywords
cosmic strings \sep axions \sep dark matter \sep Kalb--Ramond action

%% PACS codes here, in the form: \PACS code \sep code

%% MSC codes here, in the form: \MSC code \sep code
%% or \MSC[2008] code \sep code (2000 is the default)

\end{keyword}

\end{frontmatter}

%\tableofcontents

%% \linenumbers

%% main text

\section{Introduction}
\label{introduction}

Cosmic strings are one-dimensional defects that can form in spontaneous symmetry breaking~\cite{Vilenkin:2000jqa}. One example is the global $U(1)_{PQ}$ Peccei--Quinn symmetry, which was introduced to solve the strong CP problem in QCD~\cite{Peccei:1977hh,Peccei:1977ur,Weinberg:1977ma,Wilczek:1977pj}. The breaking of this symmetry post-inflation leads to the formation of a network of global strings, which radiate axions, a promising dark matter candidate~\cite{Buschmann:2021sdq,Correia:2026wnl}. In order to correctly predict the axion abundance, and hence the axion mass, we need to be able to model the dynamics of global strings and the axion radiation they emit~\cite{Gorghetto:2018myk,Gorghetto:2020qws,Saikawa:2024bta,Battye:2026whd}. However, there is a vast separation of length scales between strings that can currently be modelled in field theory simulations and the  physical length scales relevant for cosmology. Currently, state-of-the-art field theory simulations can model global strings with a length-to-width ratio estimated to be $\log(L/r_{\rm c})\sim 8-9$~\cite{Buschmann:2021sdq,Drew:2019mzc,Kaltschmidt:2026hpj}, while cosmologically relevant values in the early universe are expected to be as high as $\log(L/r_{\rm c})\sim 70$. This means that the results of field theory simulations have to be extrapolated over many orders of magnitude, which may introduce large uncertainties in predictions for the axion abundance.\\
An alternative approach to model global strings is to use the Kalb--Ramond (KR) action~\cite{Kalb:1974yc,Vilenkin:1986ku,Davis:1988rw,Dabholkar:1989ju,Battye:1995hw}, which ignores the internal structure of the strings and treats them as truly one-dimensional objects, coupled to a massless axion field. This approximation is automatically suitable for physical length scales. Indeed the length-to-width ratio of the strings only enters the dynamics via a renormalised string tension~\cite{Dabholkar:1989ju,Battye:1995hw}, and can thus be tuned directly to the physically relevant value. However, the KR action is only an effective description of the strings, and how well it actually describes their dynamics has been subject to longstanding debate~\cite{Davis:1989nj, Hagmann:1990mj, Battye:1993jv}. In this letter we present a new numerical implementation of the KR dynamics, which was a natural progression from our recent work on gravitational backreaction for Nambu--Goto strings~\cite{Gerblich:2026boa} (see also~\cite{Chernoff:2018evo}), because this allows us to similarly model the dynamics of global strings with arbitrary shapes. We test our KR string simulations for several 3D loop configurations, including circular and Kibble--Turok solutions, and compare directly with field theory simulations for the same configurations, constructed with initial conditions using the appropriate relativistic Green's functions~\cite{Battye:2026inprep}. We find excellent agreement between the two approaches which suggests that the KR action is indeed a good effective description to model global strings and can thus be used to study their dynamics at physically relevant length scales. We also note a recent study~\cite{Kaltschmidt:2026hpj} that independently investigated the relation between the KR action and field theory simulations for circular loops, and with which we make detailed comparisons.

\section{Global string dynamics}
%%\label{}

\subsection{Field theory strings}
\label{sec:FT-strings}
The simplest model that admits global string solutions is the Goldstone model of a complex scalar field $\Phi$ with a spontaneously broken $U(1)$ symmetry. The action is given by
\begin{equation}
    S = \int d^4x \sqrt{-g} \left[-(\partial_\mu \Phi)^\dagger \partial^\mu \Phi - \frac{\lambda}{4} \left(\Phi^\dagger \Phi - \eta^2\right)^2 \right]\,.
    \label{eq:Goldstone-Action}
\end{equation}
After symmetry breaking, the field acquires a vacuum expectation value $\left|\langle \Phi \rangle\right| = \eta$. We can then split the field into the modulus $\varphi=|\Phi|$ and the phase $\vartheta$ as $\Phi = \varphi e^{i\vartheta}$.\\
Away from the string core, small fluctuations about the vacuum can be written as a radial mode $\varphi=\eta+\frac{1}{\sqrt{2}}\sigma$ and a Goldstone mode $\vartheta=\frac{1}{\sqrt{2}} \frac{a}{\eta}$, where $\sigma$ and $a$ are called the \textit{saxion} and \textit{axion}, respectively. The saxion has mass $m_s=\sqrt{\lambda}\,\eta$, while the axion is massless. The inverse saxion mass sets the width of the string core, $r_{\rm c}\sim m_s^{-1}$.\\
The equation of motion for the field is
\begin{equation}
    \Box\Phi = \frac{\lambda}{2} \left(\Phi^\dagger \Phi - \eta^2\right) \Phi\,.
    \label{eq:Goldstone-EoM}
\end{equation}
Field theory simulations of isolated global string loops, and of their decay through axion radiation, have a long history~\cite{Battye:2026whd,Drew:2019mzc,Davis:1989gn,Hagmann:1990mj,Saurabh:2020pqe,Drew:2022iqz,Battye:2026iuy}.

\subsection{Kalb--Ramond strings}
\label{sec:KR-strings}
In the limit where the string length is much larger than the string width, we can ignore the internal structure of the string and treat it as a truly one-dimensional string described by an embedding $X^\mu(\zeta^a)$, $a=1,2$, coupled to a massless axion field. To do this we exploit the duality 
\begin{equation}
    \varphi^2\partial_\mu\vartheta=\frac{1}{2}\eta\epsilon_{\mu\nu\lambda\rho}\partial^\nu B^{\lambda\rho}\label{eq:KR-duality}
\end{equation} 
between a massless scalar field $\vartheta$ and an antisymmetric tensor field $B_{\mu\nu}$, the Kalb--Ramond field, in four dimensions~\cite{Kalb:1974yc,Davis:1988rw}. Such a KR string is then described by the action~\cite{Vilenkin:1986ku,Dabholkar:1989ju,Battye:1993jv}
\begin{equation}
    S = -\mu_0\int d^2\zeta \sqrt{-\gamma}\; - \frac{1}{6} \int d^4x \sqrt{-g}\: H^2 -2\pi\eta \int d^2\zeta \: B_{\mu\nu} V^{\mu\nu}\,,
    \label{eq:KR-Action}
\end{equation}
where $\mu_0$ is the bare string tension, $\gamma_{ab} = g_{\mu\nu} \partial_a X^\mu \partial_b X^\nu$ is the induced metric on the string worldsheet, $H_{\mu\nu\lambda} = \partial_\mu B_{\nu\lambda} + \partial_\nu B_{\lambda\mu} + \partial_\lambda B_{\mu\nu}$ is the field strength of $B_{\mu\nu}$, and $V^{\mu\nu} = \epsilon^{ab}\partial_a X^\mu \partial_b X^\nu$ is the antisymmetric vertex operator.\\
Varying the action with respect to $B_{\mu\nu}$ gives the equation of motion for the KR field:
\begin{equation}
    \partial_\lambda H^{\lambda\mu\nu} = 2\pi\eta J^{\mu\nu}, \quad J^{\mu\nu}(x) = \int d^2\zeta\, V^{\mu\nu}\, \delta^{(4)}(x - X(\zeta))\,.
    \label{eq:Hfield-EoM}
\end{equation}
In the Lorenz gauge $\partial_\mu B^{\mu\nu} = 0$, the equation of motion for $B_{\mu\nu}$ reduces to
\begin{equation}
    \Box B_{\mu\nu} = 2\pi\eta J_{\mu\nu}\,.
    \label{eq:Bfield-EoM}
\end{equation}
Similarly, if we vary~\eqref{eq:KR-Action} with respect to $X^\mu$, we obtain the equation of motion for the string
\begin{equation}
    \mu_0 \partial_a\left(\sqrt{-\gamma}\,\gamma^{ab}\partial_b X^\rho\right) = 2\pi\eta H^{\rho}_{\;\;\mu\nu} V^{\mu\nu}\,.
\end{equation}
Imposing the temporal-transverse gauge $\zeta^0 = t$, $\mathbf{\dot{X}} \cdot \mathbf{\acute{X}} = 0$, the equation of motion for the string becomes
\begin{equation}
    \mu_0 \left[\partial_t\left(\epsilon\dot{X}^{\rho}\right)-\partial_\zeta\left(\frac{1}{\epsilon}\acute{X}^{\rho}\right)\right]= \Fc^\rho\,,
    \label{eq:String-EoM-bare}
\end{equation}
where $\epsilon = \sqrt{\frac{\mathbf{\acute{X}}^2}{1-\mathbf{\dot{X}}^2}}$ and $\Fc^\rho = -2\pi\eta H^{\rho}_{\;\;\mu\nu} V^{\mu\nu}$ is the backreaction on the string due to the KR self- and radiation fields.\\
We can solve~\eqref{eq:Bfield-EoM} using the retarded Green's function for the wave operator in four dimensions, $G_{\rm ret}(x,x') = -\frac{1}{4\pi}\delta_{\rm ret}\left[\sigma(x,x')\right]$, with $\sigma(x,x') = \frac{1}{2}(x-x')^2$ the Synge world function.
% The solution is
% \begin{equation}
%     B_{\mu\nu}(x) = -\frac{\eta}{2} \int d^2\zeta V_{\mu\nu}\, \delta_{\rm ret}\left[\sigma(x,X(\tau,\zeta))\right]\,.
% \end{equation}
Using the delta function identity $\delta_{\rm ret}[\sigma(x,X(\tau,\zeta))] = \frac{\delta(\tau-\tau_{\rm ret})}{|\partial_\tau \sigma|}$, where $\tau_{\rm ret}$ is the retarded solution of $\sigma(x,X(\tau_{\rm ret},\zeta))=0$, we can compute the field $B_{\mu\nu}$ and its derivative $\partial_\rho B_{\mu\nu}$ via the Li\'enard--Wiechert potentials~\cite{Battye:1995hw}
\begin{align}
    B_{\mu\nu} &= -\frac{\eta}{2} \oint d\zeta \left[\frac{V_{\mu\nu}}{r_1}\right]_{\tau_{\rm ret}}\,,\label{eq:B-Integral}\\
    \partial_\rho B_{\mu\nu} &= +\frac{\eta}{2} \oint d\zeta \left[\frac{1}{r_1} \partial_\tau\left(\frac{V_{\mu\nu}\,\Omega_\rho}{r_1}\right)\right]_{\tau_{\rm ret}}\,,\label{eq:partial-B-Integral}
\end{align}
where $\Omega_\rho = x_\rho - X_\rho(\tau,\zeta)$ and $r_1 = -\Omega_\mu \dot{X}^\mu$.\\
To evaluate the backreaction at a field point $\zeta_0$, we split the integral into a near zone of proper length $\Delta$ around $\zeta_0$, and a far zone outside of this region. Schematically,
\begin{equation}
    \Fc = \oint d\zeta \left[\cdot\right] = \underbrace{\int_{|\acute{\mathbf{X}}(\zeta_0)|\,|\zeta-\zeta_0| < \Delta} d\zeta \left[\cdot\right]}_{\Fc_{\rm near}(\Delta)} + \underbrace{\int_{|\acute{\mathbf{X}}(\zeta_0)|\,|\zeta-\zeta_0| > \Delta} d\zeta \left[\cdot\right]}_{\Fc_{\rm int}(\Delta)}\,.
    \label{eq:Near-far-split}
\end{equation}
Each of the two parts individually depends on the cutoff $\Delta$, but the total $\Fc$ does not. The far zone contribution $\Fc_{\rm int}(\Delta)$ is finite and can be evaluated numerically using~\eqref{eq:partial-B-Integral}.\\
The near zone contribution is divergent, but we can treat it analytically following the approach in~\cite{Chernoff:2018evo} by expanding the integrand around $\zeta_0$. Furthermore, we regularise the Green's function $G_{\rm ret}(x,x')\to G_{\rm ret, \delta}(x,x')=-\frac{1}{4\pi}\delta_{\rm ret}[\sigma(x,x')+\frac{1}{2}\delta^2]$ with the regulariser $\delta\ll\Delta$. The result is
\begin{equation}
    \Fc^\rho_{\rm near}(\Delta) = -2\pi\eta^2 \ln\left(\frac{2\Delta}{\delta}\right)\Ec^\rho + \Fc^\rho_{\rm fp},
    \label{eq:Near-zone-force}
\end{equation}
where $\Ec^\rho = \partial_t\left(\epsilon\dot{X}^\rho\right)-\partial_\zeta\left(\frac{1}{\epsilon}\acute{X}^\rho\right)$ and $\Fc^\rho_{\rm fp}$ is the finite part of the near zone contribution, given by
\begin{equation}
    \Fc^\rho_{\rm fp}=-2\pi\eta^2\left\{\partial_\zeta\left(\frac{\acute{X}^\rho}{\epsilon}\right)-\frac{1}{2\phi}\left[\partial_t\left(\epsilon\phi\right)\dot{X}^\rho+\partial_\zeta\left(\frac{\phi}{\epsilon}\right)\acute{X}^\rho\right]\right\}\,,
    \label{eq:Fieldpoint-Force}
\end{equation}
where $\phi=\sqrt{-\gamma}$. Including this finite part is important to correctly reproduce the dynamics of the string. As we will see in Sec.~\ref{sec:Circular-loop}, omitting it would lead to a significant discrepancy between the KR and field theory simulations. Note that the divergent part of the near zone contribution is proportional to the equation of motion operator $\Ec^\rho$ from~\eqref{eq:String-EoM-bare}, so that it can be absorbed into a renormalisation of the string tension~\cite{Battye:1995hw,Copeland:1990qu,Battye:1994qa,Buonanno:1998kx,Buonanno:1998is}. Plugging in the near and far zone contributions of $\Fc^\rho$ into~\eqref{eq:String-EoM-bare} we obtain
\begin{equation}
    \bar{\mu}(\Delta) \Ec^\rho = \Fc^\rho_{\rm fp} + \Fc^\rho_{\rm int}(\Delta)\equiv \bar{\Fc}^\rho(\Delta)\,,
    \label{eq:RK-EoM-Renormalised}
\end{equation}
where $\bar{\mu}(\Delta) = \mu_0 + 2\pi\eta^2 \ln\left(\frac{2\Delta}{\delta}\right)$ is the renormalised string tension, and $\bar{\Fc}^\rho(\Delta)$ is the renormalised force on the string. Note that $\bar{\mu}(\Delta)$ and $\bar{\Fc}^\rho(\Delta)$ both depend on the cutoff $\Delta$, but the result we obtain from the equation of motion~\eqref{eq:RK-EoM-Renormalised} does not, since the $\Delta$-dependence on both sides of the equation cancels. This is as we would expect, since the split into near and far zone in~\eqref{eq:Near-far-split} was arbitrary.

\section{Numerical Implementation}
\subsection{Field theory simulations}

We initialise each unit-winding loop on a uniform cubic lattice from a prescribed Nambu--Goto (NG) history \(X^\mu(\tau,\zeta)\)~\cite{Battye:2026inprep}. At each lattice
point we evaluate the retarded integral~\eqref{eq:partial-B-Integral} on this history and obtain \(\partial_\mu\vartheta\) from the
scalar--tensor duality~\eqref{eq:KR-duality}, taking
\(\varphi=\eta\) in the exterior.

Let \(\Omega_{\rm ret}\) be the oriented solid angle subtended at
\(\mathbf x\) by the retarded curve
\(\mathbf X(\tau_{\rm ret}(\zeta),\zeta)\), and let
\(\widehat{\boldsymbol\Omega}\) be the unit vector from the source element to \(\mathbf x\). We reconstruct the phase relative to its vacuum value \(\theta\) as
\begin{equation}
 \vartheta-\theta
 =\frac{\Omega_{\rm ret}}{2}
 -\frac12\oint d\zeta\,
 \left[
 \frac{(\mathbf{\dot X}\times\mathbf{\acute{X}})
       \cdot\widehat{\boldsymbol\Omega}}{r_1}
 \right]_{\tau_{\rm ret}}
 \pmod{2\pi}\,.
\end{equation}
For a stationary source the integral vanishes.

To assign the modulus, we first tabulate the radial profile
\(\varphi_0(\rho)\) of a static straight string of unit winding,
\begin{equation}
 \frac{1}{\rho}\frac{d}{d\rho}
 \left(\rho\frac{d\varphi_0}{d\rho}\right)
 -\frac{\varphi_0}{\rho^2}
 -\frac{\lambda}{2}(\varphi_0^2-\eta^2)\varphi_0=0\,,
\end{equation}
with \(\varphi_0(0)=0\) and \(\varphi_0(\infty)=\eta\). At each
off-core lattice point we use the phase gradient to set
\begin{align}
 \mathcal I &\equiv \partial_\mu\vartheta\,\partial^\mu\vartheta
 =|\nabla\vartheta|^2-(\partial_t\vartheta)^2,\\
 \varphi &=
 \begin{cases}
  \varphi_0(\mathcal I^{-1/2}), & \mathcal I>0\,,\\
  \sqrt{\eta^2-2\mathcal I/\lambda}, & \mathcal I\leq0\,.
 \end{cases}
\end{align}
We set \(\Phi=0\) at lattice points identified as lying on the core.

For moving loops we construct the two initial fields independently
at \(t=-\Delta t\) and \(t=0\). We then evolve \(\Phi\) freely
according to Eq.~\eqref{eq:Goldstone-EoM}. With lattice spacing
\(\Delta x\) and time step \(\Delta t\), the interior update is
\begin{equation}
 \frac{\Phi_{j+1}-2\Phi_j+\Phi_{j-1}}{(\Delta t)^2}
 =\nabla_{\Delta x}^2\Phi_j
 -\frac{\lambda}{2}\bigl(|\Phi_j|^2-\eta^2\bigr)\Phi_j\,,
\end{equation}
where \(\nabla_{\Delta x}^2\) is the seven-point Laplacian. On each
box face we impose \((\partial_t+\partial_n)\Phi=0\), with
\(\partial_n\) the outward normal derivative. We measure field
amplitudes in units of \(\eta\) and lengths and times in units of \(m_s^{-1} = (\sqrt{\lambda}\,\eta)^{-1}\), which sets the core width \(r_{\rm c}\). For accurate evolution the numerical grid resolution must satisfy $\Delta x\ll r_{\rm c} /\gamma$, where the string Lorentz factor $\gamma $ accounts for relativistic contraction.\footnote{For our current simulations, we expect the KR correspondence to field theory to break down at modest $\gamma \simeq {\cal O} (3)$ for numerical reasons and when the string curvature ${\cal R} \simeq {\cal O}(10)\,r_{\rm c}$ due to massive excitations.}

\subsection{Kalb--Ramond simulations}

For the KR strings we solve the renormalised equation of motion~\eqref{eq:RK-EoM-Renormalised}. To do so we define the left- and right-moving modes $\boldsymbol{\alpha} = \mathbf{\acute{X}} - \epsilon\mathbf{\dot{X}}$ and $\boldsymbol{\beta} = \mathbf{\acute{X}} + \epsilon\mathbf{\dot{X}}$. Using these we can rewrite~\eqref{eq:RK-EoM-Renormalised} as a system of first-order-in-time equations:
\begin{align}
    \dot{\epsilon} &= \frac{1}{\bar{\mu}(\Delta) }\bar{\Fc}^0(\Delta)\,,\\
    \boldsymbol{\dot{\alpha}} &= -\left(\frac{\boldsymbol{\alpha}}{\epsilon}\right)'-\frac{1}{\bar{\mu}(\Delta)}\boldsymbol{\bar{\Fc}}(\Delta)\,,\\
    \boldsymbol{\dot{\beta}} &= \left(\frac{\boldsymbol{\beta}}{\epsilon}\right)'+ \frac{1}{\bar{\mu}(\Delta)}\boldsymbol{\bar{\Fc}}(\Delta)\,,\\
    \mathbf{\dot{X}} &= \frac{1}{2\epsilon}\left(\boldsymbol{\beta}-\boldsymbol{\alpha}\right)\,,
\end{align}
which we evolve numerically using a fourth-order Runge--Kutta scheme.

The renormalised force $\bar{\Fc}^\rho(\Delta)$ in~\eqref{eq:RK-EoM-Renormalised} consists of the field point term~\eqref{eq:Fieldpoint-Force}, which we evaluate from finite differences of the local state, and the far zone integral~\eqref{eq:partial-B-Integral}, which becomes a sum over all grid points outside the near zone. The near zone is fixed in proper length: at each field point we exclude the neighbouring grid points within proper distance $\Delta$. The renormalised tension $\bar{\mu}(\Delta)$ is then the same at every point of the string.

Similarly to the field theory simulations, we also need to provide initial conditions to the KR simulation. To be more precise, we need to provide an entire initial history of the loop to compute the retarded far zone integral. For most of this letter we will use the NG solution as the loop's past. However, for the circular loop released from rest, we will also consider the case where it is held static before being released, as was studied in~\cite{Kaltschmidt:2026hpj}.

In order to compare the field theory and KR dynamics of global strings, we need to translate between field theory and KR quantities. Matching the two descriptions for a straight string we obtain
\begin{equation}
    \frac{\bar{\mu}(\Delta)}{2\pi\eta^2} = c_{\rm FT} + \ln(2m_s\Delta)\,,
\end{equation}
where $c_{\rm FT}=0.0347$ for a complex scalar field~\cite{Kaltschmidt:2026hpj} and $m_s$ is the saxion mass introduced in Sec.~\ref{sec:FT-strings}. For more details see~\ref{app:matching}. We furthermore introduce the dimensionless tension parameter $\Tc=c_{\rm FT}+\ln(m_s R_0)$ to write:
\begin{equation*}
    \frac{\bar{\mu}(\Delta)}{2\pi\eta^2} = \Tc + \ln\left(\frac{2\Delta}{R_0}\right)\,,
\end{equation*}
where the cutoff $\Delta$ is now expressed relative to the initial loop radius $R_0$, and $\Tc$ is completely fixed by the given field theory configuration. For a loop released at velocity $v$ we use the maximal radius the loop would reach in the absence of backreaction, $R_{\max} = \gamma_0 R_0$ with $\gamma_0 = (1-v^2)^{-1/2}$, instead to define $\Tc = c_{\rm FT} + \ln(m_s R_{\max})$.

While the equation of motion~\eqref{eq:RK-EoM-Renormalised} is independent of $\Delta$ analytically, the truncation of the near zone expansion leaves an $\Oc(\Delta)$ error numerically. We therefore evolve every configuration with a few different values of the cutoff, and extrapolate the results to $\Delta\to0$.

\section{Results}

\subsection{Circular loops}
\label{sec:Circular-loop}
Let us first consider the simplest case of a circular loop, described by
\begin{equation}
    X^\mu(t,\zeta) = \left(t, R(t)\cos\zeta, R(t)\sin\zeta, 0\right)\,,
\end{equation}
where $R(t)$ is the loop radius. In the absence of backreaction the NG solution is $R_{\rm NG}(t) = R_{\max}\cos(t/R_{\max})$, where we choose $t=0$ as the time at which the loop reaches its maximal radius $R_{\max}$. We first consider loops released from rest, $v=0$, and then loops released with an outward initial velocity $v>0$.
\begin{figure}
    \centering
    \includegraphics[width=\columnwidth]{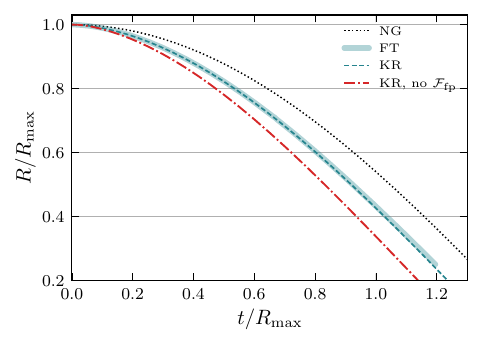}
    \caption{A loop released from rest with $R_0=78.75$. The radius $R(t)$ normalised by $R_{\max}=R_0$ for our field theory loop (translucent line), compared to the KR string with a NG past at the matched tension $\Tc$ (dashed line) and the NG solution (dotted line). The dash-dotted line shows the KR string without the field point term~\eqref{eq:Fieldpoint-Force}.}
    \label{fig:KR-rest}
\end{figure}
Figure~\ref{fig:KR-rest} shows the evolution of the radius of a loop released from rest in field theory and matched KR simulations with a NG past. It shows that the backreacted loop shrinks faster than the NG solution. The field theory loops follow the KR string closely for much of the evolution. We do not follow the final collapse, when $R$ approaches the core width $r_{\rm c}$: there the thin-string description underlying the KR action no longer applies anyway, and our field theory simulations also become unreliable. We can further see the importance of the field point term~\eqref{eq:Fieldpoint-Force}. If we omit it the loop would shrink significantly faster, and not match the field theory results nearly as well.\\
We can quantify the faster collapse by measuring how much sooner the KR loop shrinks to half its initial radius compared to the NG solution. Following~\cite{Kaltschmidt:2026hpj} we define the halving time advance
\begin{equation}
    T_{1/2} = 1 - \frac{t_{1/2}}{t_{1/2}^{\rm NG}},
\end{equation}
where $t_{1/2}$ is the time it takes for the loop to shrink to half its initial radius, and $t_{1/2}^{\rm NG}$ is the corresponding time for an equivalent NG loop.\\
The larger the tension $\Tc$, the smaller this halving time advance. We fit this using a phenomenological model
\begin{equation}
    T_{1/2} = \frac{A}{\Tc} + \frac{B}{\Tc^2} + \Oc(\Tc^{-3})\,,\label{eq:Halving-Time-Pheno}
\end{equation}
where $A$ and $B$ are fit parameters we determine from our simulations.\\
Table~\ref{tab:Halving-Advance} shows the values obtained for $A$ and $B$ for different simulations. For a static past we compare to the two-dimensional adaptive mesh refinement (AMR) simulations of~\cite{Kaltschmidt:2026hpj}. 
The fit parameters of the KR string with a static past agree very well with the two-dimensional AMR results within the uncertainty. 
For a NG past we find that the KR results are consistent with the field theory ones, although the uncertainties are larger.
This is because our field theory simulations only cover a small range of tensions, $\Tc \in [4.0, 4.7]$. Over such a short range the two fit parameters are strongly degenerate, so a small shift in $A$ can be compensated by a correspondingly larger shift in $B$, and neither is well constrained individually. Nevertheless, we can see that the KR action describes the dynamics of a global collapsing loop well, and can even correctly account for the effect of the loop's past history. The field point term~\eqref{eq:Fieldpoint-Force} is essential for this agreement. If we omit it, the same KR dynamics give a much larger halving time advance, and hence a much larger value of $A$, than the field theory result. This missing term therefore accounts for the disagreement between the KR and field theory descriptions reported in~\cite{Kaltschmidt:2026hpj}\footnote{Note that our estimate of $B$ differs from the result in~\cite{Kaltschmidt:2026hpj} due to a conventional difference in the way $\Tc$ is defined, which affects $B$, but leaves $A$ largely unchanged.}.
\begin{table}
    \small
    \centering
    \caption{The fit parameters $A$ and $B$ from~\eqref{eq:Halving-Time-Pheno} for field theory (FT) and KR simulations of loops released from rest, with a static or NG past, over the range of tensions $\Tc$ given. The row ``KR, no $\Fc_{\rm fp}$'' omits the field point term~\eqref{eq:Fieldpoint-Force}.}
    \label{tab:Halving-Advance}
    \begin{tabular}{l c c cc}
    \toprule
    & Past & $\Tc$ & $A$ & $B$\\
    \midrule
    KR & static & $4$--$9$ & $0.94 \pm 0.01$ & $0.14 \pm 0.05$\\
    KR, no $\Fc_{\rm fp}$ & static & $4$--$9$ & $1.30 \pm 0.01$ & $-0.27 \pm 0.07$\\
    FT~\cite{Kaltschmidt:2026hpj} & static & $4$--$9$ & $0.951 \pm 0.007$ & $0.04 \pm 0.06$\\
    KR & NG & $4.0$--$4.7$ & $0.42 \pm 0.02$ & $0.51 \pm 0.11$\\
    FT & NG & $4.0$--$4.7$ & $0.39 \pm 0.02$ & $0.56 \pm 0.10$\\
    \bottomrule
    \end{tabular}
\end{table}

\begin{figure}
    \centering
    \includegraphics[width=\columnwidth]{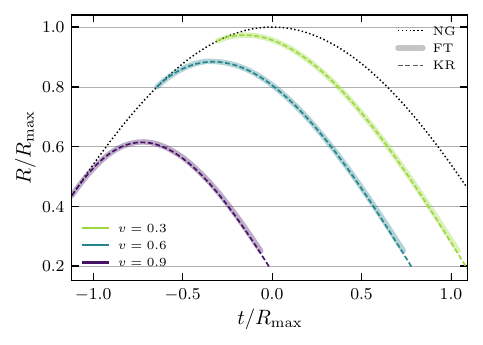}
    \caption{The radius $R(t)$ normalised by $R_{\max}$ for our field theory loops with $R_0=78.75$ released with different initial outward velocities $v$ (translucent lines), compared to the KR strings at the matched tensions $\Tc$ (dashed lines) and the NG solution (dotted line). Note that the time axis is such that $t=0$ corresponds to the time when the NG loop reaches $R_{\max}$.}
    \label{fig:KR-velocities}
\end{figure}
Let us now turn to loops released with an outward velocity $v>0$. As mentioned previously this means we have to always initialise the loop with a NG past. Figure~\ref{fig:KR-velocities} shows the evolution of the field theory and KR loops released with different velocities. We have arranged the plots such that a simulation with initial velocity $v$ starts at a time $t=-R_{\max}\arcsin(v)$, when the corresponding NG loop has velocity $v$. Both loops fall short of the NG peak radius $R_{\max}$ and then shrink faster, and the KR string tracks the field theory loop throughout.

To compare the two simulations more quantitatively we measure the peak radius $R_{\rm peak}$ reached by the KR and field theory loops, and compare it to the maximal radius $R_{\max}$ of the corresponding NG solution. Table~\ref{tab:Peak-Deficit} shows the values of $\mathcal{T}\,(1 - R_{\rm peak}/R_{\max})$ for different initial velocities and radii, as well as the relative difference between the field theory and KR results. We can see that they are consistent with each other. Where they differ, they do so by at most $2.3\%$, and the difference decreases as $R_0$, and with it $\Tc$, increases. This is a further indication that the KR string is a good effective description of a global field theory string.

\begin{table}
    \small
    \centering
    \caption{The peak radius deficit of the field theory (FT) and KR loops versus the NG solution for a selection of initial velocities $v$ and radii $R_0$. The tension $\mathcal{T}$ is matched to the field theory configurations via $\mathcal{T} = c_{\rm FT} + \ln(\gamma_0 m_s R_0)$, where $\gamma_0 = (1-v^2)^{-1/2}$. The last column shows the relative difference $\mathrm{FT}/\mathrm{KR}-1$ in percent.}
    \label{tab:Peak-Deficit}
    \begin{tabular}{crc ccr}
    \toprule
     & & & \multicolumn{3}{c}{$\mathcal{T}\,(1 - R_{\rm peak}/R_{\max})$}\\
    \cmidrule(lr){4-6}
    $v$ & $R_0$ & $\mathcal{T}$ & FT & KR & Diff.\ (\%)\\
    \midrule
    0.3 & 52.5 & 4.04 & 0.120 & 0.122 & $-1.1$\\
     & 78.75 & 4.45 & 0.119 & 0.119 & $-0.1$\\
     & 105 & 4.74 & 0.117 & 0.117 & $+0.1$\\
    \addlinespace
    0.6 & 52.5 & 4.22 & 0.529 & 0.541 & $-2.3$\\
     & 78.75 & 4.62 & 0.531 & 0.536 & $-1.0$\\
     & 105 & 4.91 & 0.531 & 0.534 & $-0.5$\\
    % \addlinespace
    % 0.8 & 52.5 & 4.51 & 1.225 & 1.229 & $-0.3$\\
    %  & 78.75 & 4.91 & 1.229 & 1.235 & $-0.4$\\
    %  & 105 & 5.20 & 1.238 & 1.239 & $-0.1$\\
    \addlinespace
    0.9 & 52.5 & 4.83 & 1.971 & 1.994 & $-1.2$\\
     & 78.75 & 5.23 & 2.010 & 2.017 & $-0.4$\\
     & 105 & 5.52 & 2.034 & 2.032 & $+0.1$\\
    \bottomrule
    \end{tabular}
\end{table}

\subsection{Kibble--Turok loop}
\label{sec:KT}
Circular loops are a very special case. As a less symmetric validation test for our methodology we consider the Kibble--Turok loop~\cite{Kibble:1982cb,Turok:1984cn}, described by~\cite{Vilenkin:2000jqa}
\begin{align}
    \begin{split}
    \mathbf{X}(t,\zeta) &= \frac{L}{4\pi}\Big(
        (1-\alpha)\sin\zeta_- + \frac{\alpha}{3}\sin 3\zeta_- + \sin\zeta_+,\\
        &\qquad-(1-\alpha)\cos\zeta_- - \frac{\alpha}{3}\cos 3\zeta_- - \cos\phi\cos\zeta_+,\\
        &\qquad-2\sqrt{\alpha(1-\alpha)}\cos\zeta_- - \sin\phi\cos\zeta_+\Big)\,,
    \label{eq:KT-loop}
\end{split}
\end{align}
with $\zeta_\pm = \frac{2\pi}{L}(\zeta\pm t)$, and the two parameters $0\leq\alpha\leq1$ and $-\pi<\phi\leq\pi$. $L$ is the invariant length of the loop.
Without backreaction the loop oscillates with period $L/2$ and forms a cusp at $t=L/4$. Since the loop no longer has a single radius, we define the tension via the invariant length, $\Tc = c_{\rm FT} + \ln(m_s R)$, where $R=\frac{L}{2\pi}$. During the evolution we track the proper length of the string %geometric length?
\begin{equation}
    \ell = \oint d\zeta\,|\acute{\mathbf{X}}|\,.
\end{equation}
\begin{figure}
    \centering
    \includegraphics[width=\columnwidth]{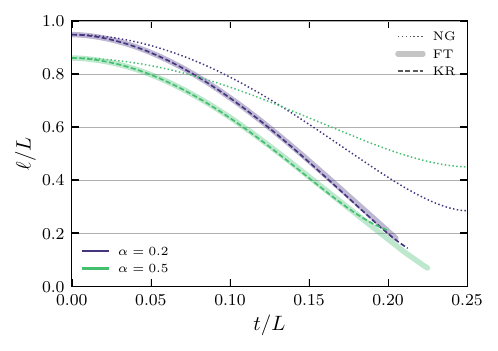}
    \caption{Kibble--Turok loops~\eqref{eq:KT-loop} with $\alpha=0.2$, $\phi=0$ and $\alpha=0.5$, $\phi=0$. The proper length $\ell$ of the field theory loops (translucent lines), the KR string (dashed lines) and the NG solution (dotted lines), in units of the invariant length $L$. The field theory and KR curves end where the evolution breaks down, shortly before the NG cusp at $t=L/4$.}
    \label{fig:KT-loop}
\end{figure}
Figure~\ref{fig:KT-loop} shows the result for two members of the Kibble--Turok family. Backreaction makes both loops shrink much faster than the NG solution: by $t/L=0.2$ the field theory loops are only $50\%$ ($\alpha=0.2$) and $35\%$ ($\alpha=0.5$) as long as the NG loop. Without any free parameter the KR string follows the field theory loops closely for much of the evolution. 
The field theory loops shrink to zero length around $t/L\approx0.25$--$0.27$, i.e.\ around the time of the first cusp, so that the NG cusp is never realised. To actually simulate the evolution through this phase requires simulating much longer field theory strings and a treatment of the near zone close to the cusp, which we leave for future work.
% Notation: L = initial invariant length 2 pi R, ell(t) = proper length (collaborators' files call proper length L!). t/l below = t/L.
% Not mentioned: larger-cutoff N500 runs go through the cusp and the KR loop re-expands while FT vanishes (not converged); energy rise before the cusp.

\section{Summary and conclusions}
%%\label{}

We have introduced a new numerical implementation of the Kalb--Ramond action for global strings, which allows us to simulate the evolution of arbitrary string loops with backreaction. Comparisons with field theory simulations across a range of loop configurations and initial conditions reveal excellent agreement within the expected regime of applicability, without any free parameters. This lends strong support to the KR action as an effective description of global string dynamics and motivates its application to loops with length-to-width ratios far beyond those accessible to field theory simulations. We leave the extension of our formalism to accurately model cusps and the computation of  emitted radiation spectra to future work.

\section*{Acknowledgements}
We would like to thank Ivan Rybak for useful discussions at the
workshop ``Universe Unravelled: Cosmic strings at 50'' in
Cambridge. L.G. is a member of the DIS-CDT supported by the STFC DTP. This work used the DiRAC@Durham facility managed by the Institute for Computational Cosmology on behalf of the STFC DiRAC HPC Facility (www.dirac.ac.uk). The equipment was funded by BEIS capital funding via STFC capital grants ST/P002293/1, ST/R002371/1 and ST/S002502/1, Durham University and STFC operations grant ST/R000832/1. DiRAC is part of the National e-Infrastructure.
%% The Appendices part is started with the command \appendix;
%% appendix sections are then done as normal sections

% \section*{Declaration of generative AI and AI-assisted technologies in the manuscript preparation process}
% During the preparation of this work the authors used large language models, including Claude Code and GitHub Copilot, to debug our code and assist with the creation and checking of the manuscript. After using these tools, the authors reviewed and edited the content as needed and take full responsibility for the content of the published article.

\appendix

\section{Matching field theory and Kalb--Ramond}
\label{app:matching}
In order to match the field theory and Kalb--Ramond descriptions of global strings, we need to relate the string tension $\mu_0$ in~\eqref{eq:KR-Action} to the energy per unit length of a field theory string. To do this we follow the procedure in~\cite{Kaltschmidt:2026hpj} and consider a static, straight string along the $z$-axis. In cylindrical coordinates $(r, \theta, z)$, the field configuration can then be written as $\Phi = \eta f(r)e^{i\theta}$. Plugging this ansatz into~\eqref{eq:Goldstone-EoM} we find that the radial profile $f(r)$ satisfies the equation
\begin{equation}
    f'' + \frac{f'}{r} - \frac{f}{r^2} - \frac{1}{2}m_s^2f(f^2-1) = 0\,,
    \label{eq:Radial-Field-Eq}
\end{equation}
where $m_s = \sqrt{\lambda}\,\eta$ is the saxion mass. We furthermore impose the boundary conditions $f(0) = 0$ and $f(r) \to 1$ as $r \to \infty$.\\
Full solutions to~\eqref{eq:Radial-Field-Eq} have to be found numerically, but we can find approximate solutions in the asymptotic regions. Close to the string for $r \ll m_s^{-1}$, the nonlinear terms can be neglected and the solution is $f(r) \propto m_s r$, while far from the string for $r \gg m_s^{-1}$, the solution is $f(r) \sim 1 - (m_s r)^{-2}$.\\
Now we can compute the energy per unit length of the string by integrating the energy density of the field configuration over a disk of radius $\rho$ in the $xy$-plane. This gives us:
\begin{align*}
\mu_{\rm FT}(\rho) &= 2\pi \eta^2\int_0^\rho r\,dr\,\left[f'^2 + \frac{f^2}{r^2} + \frac{1}{4}m_s^2\left(f^2 - 1\right)^2\right]\\
&= 2\pi \eta^2\int_0^{m_s\,\rho} x\,dx\,\left[f'^2 + \frac{f^2}{x^2} + \frac{1}{4}\left(f^2 - 1\right)^2\right]\,,
\end{align*}
where $x= m_s r$ is a dimensionless radial coordinate. Since $f \sim 1 - x^{-2}$ far away from the string the integrand tends to $1/x$, and the energy per unit length diverges logarithmically with $\rho$. For $\rho\gg m_s^{-1}$ we can then write the energy per unit length as
\begin{equation}
\mu_{\rm FT}(\rho) \simeq 2\pi \eta^2\big[c_{\rm FT} + \ln(m_s\rho)\big]\, ,
\label{eq:muFT}
\end{equation}
where $c_{\rm FT}$ is a constant that needs to be determined numerically via
\begin{equation}
c_{\rm FT} \equiv \lim_{\rho\to\infty}\left[\frac{\mu_{\rm FT}(\rho)}{2\pi \eta^2} - \ln(m_s\rho)\right]=0.0347.
\end{equation}

Similarly, we can compute the energy per unit length of the same static, straight string in the Kalb--Ramond description, $X^\mu = (t,0,0,\zeta)$. The backreaction results in Sec.~\ref{sec:KR-strings} were obtained using the regularised Green's function $G_{\rm ret,\delta}$. If we now want to match the Kalb--Ramond description to the field theory, we need to use the same regularisation scheme, to be consistent with the force calculation. To do so we rewrite the action~\eqref{eq:KR-Action} by integrating by parts and using the field equation~\eqref{eq:Hfield-EoM} to obtain the on-shell effective action for the string worldsheet
\begin{equation}
    S_{\rm eff}[X] = -\mu_0\int d^2\zeta\sqrt{-\gamma} - \pi\eta\int d^4x\,B_{\mu\nu}J^{\mu\nu}\,.
    \label{eq:S-eff}
\end{equation}
We then replace the field $B_{\mu\nu}$ by the regularised field $B_{\mu\nu,\delta}$, which is defined via~\eqref{eq:B-Integral} with $G_{\rm ret}\to G_{\rm ret,\delta}$. This gives us the regularised effective action
\begin{equation}
    S_{\rm eff, \delta}[X] = -\mu_0\int d^2\zeta\sqrt{-\gamma} - \pi\eta\int d^4x\,B_{\mu\nu,\delta}J^{\mu\nu}\,,
    \label{eq:S-eff-regularised}
\end{equation}
which reproduces the near zone expansion~\eqref{eq:Near-zone-force} in the main text.

For a static straight string we have $B_{\mu\nu,\delta}J^{\mu\nu}=2B_{tz,\delta}\,\delta^{(2)}(\mathbf{x}_\perp)$, so that the effective action becomes
\begin{equation}
    S_{\rm eff,\delta} = -\int dt\,dz\,\big[\mu_0+2\pi\eta\,B_{tz,\delta}(0)\big]\,.
    \label{eq:S-eff-static}
\end{equation}
Since the configuration is static, the energy is minus the Lagrangian, and the energy per unit length is
\begin{equation}
    \mu_{\rm KR}^{\rm tot} = \mu_0 + 2\pi\eta\,B_{tz,\delta}(0)\,.
\end{equation}
We see that the string itself contributes the usual $\mu_0$, but there is an additional contribution from the KR field, $2\pi\eta\,B_{tz,\delta}(0)$. From~\eqref{eq:B-Integral} with $G_{\rm ret,\delta}$, the field of the infinite straight string is
\begin{equation}
    B_{tz,\delta}(r) = \frac{\eta}{2}\int_{-\infty}^{\infty}\frac{d\zeta}{\sqrt{r^2+\zeta^2+\delta^2}}\,,
\end{equation}
which diverges logarithmically at large $|\zeta|$. This is the same infrared divergence of a global string that makes $\mu_{\rm FT}(\rho)$ grow as $\ln\rho$. As in the field theory, we therefore compare energies within a disk of radius $\rho$ around the string. Let us consider
\begin{align*}
    B_{tz,\delta}(0)-B_{tz,\delta}(r) &= \frac{\eta}{2}\int_{-\infty}^{\infty}d\zeta\left[\frac{1}{\sqrt{\zeta^2+\delta^2}}-\frac{1}{\sqrt{r^2+\zeta^2+\delta^2}}\right]\\
     &= \frac{\eta}{2}\ln\left(\frac{r^2+\delta^2}{\delta^2}\right)\,.
\end{align*}
We define the KR energy per unit length within $\rho$ as the self-energy with the exterior $r>\rho$ removed
\begin{equation}
    \mu_{\rm KR}(\rho) \equiv \mu_0 + 2\pi\eta\,\big[B_{tz,\delta}(0)-B_{tz,\delta}(\rho)\big]\,.
    \label{eq:muKR}
\end{equation}
To see that this is the right quantity, consider the exterior far away from the string, $r\gg\delta$. There the regulator is negligible and $B_{tz,\delta}\simeq B_{tz}$ is just the field of a line source, with $\partial_rB_{tz}=-\eta/r$. From the duality~\eqref{eq:KR-duality} away from the string core, the KR energy density $\varepsilon_{\rm KR}=(\partial_rB_{tz})^2=\eta^2/r^2$ then coincides with the field theory density $\varepsilon_{\rm FT}=\eta^2|\nabla\vartheta|^2=\eta^2/r^2$ there.\footnote{Near the string, $\mu_{\rm KR}(\rho)$ is \emph{not} the integral of $(\partial_rB_{tz,\delta})^2$ over the disk. The latter is quadratic in the regularised field and corresponds to the kernel $G_\delta(-\nabla^2)G_\delta$. That is the energy of a physically smeared source, $\nabla_\perp^2B_{tz,\delta}\neq-2\pi\eta\,\delta^{(2)}(\mathbf{x}_\perp)$, and not of the regularised action~\eqref{eq:S-eff-regularised} that yields the force in the main text. Using it together with~\eqref{eq:Fieldpoint-Force} would mix two regularisation schemes.} Now using the identity $(\partial_rB)^2=\frac1r\partial_r(rB\,\partial_rB)-B\,\nabla_\perp^2B$ and the fact that away from the string core $\nabla_\perp^2B_{tz}=0$ we can compute the KR energy in an annulus $\rho<r<\rho'$ as
\begin{equation*}
    \int_{\rho<r<\rho'}d^2\mathbf{x}_\perp\,(\partial_rB_{tz})^2 = 2\pi\eta\,\big[B_{tz}(\rho)-B_{tz}(\rho')\big] = 2\pi\eta^2\ln\left(\frac{\rho'}{\rho}\right)\,.
\end{equation*}
The left-hand side is the KR field energy in the annulus. The middle expression is $\mu_{\rm KR}(\rho')-\mu_{\rm KR}(\rho)$ from~\eqref{eq:muKR}, and the right-hand side is $\mu_{\rm FT}(\rho')-\mu_{\rm FT}(\rho)$ from~\eqref{eq:muFT}. So $\mu_{\rm KR}(\rho)$ grows with $\rho$ exactly by the field energy added outside $\rho$, and this growth is the same as in the field theory. The difference $\mu_{\rm KR}(\rho)-\mu_{\rm FT}(\rho)$ is therefore independent of $\rho$ for $\rho\gg\delta,\,m_s^{-1}$, and matching at one such radius will match at all of them. 

Now, evaluating~\eqref{eq:muKR}, the self-energy within $\rho$ is
\begin{align}
    \mu_{\rm self}(\rho) &\equiv 2\pi\eta\,\big[B_{tz,\delta}(0)-B_{tz,\delta}(\rho)\big]
    = \pi\eta^2\ln\left(\frac{\rho^2+\delta^2}{\delta^2}\right)\nonumber\\
    &= 2\pi\eta^2\ln\left(\frac{\rho}{\delta}\right)+\Oc\left(\frac{\delta^2}{\rho^2}\right)\,.
    \label{eq:mu-self}
\end{align}
Matching $\mu_{\rm KR}(\rho)=\mu_0+\mu_{\rm self}(\rho)=\mu_{\rm FT}(\rho)$ fixes the bare tension
\begin{equation}
    \frac{\mu_0(\delta)}{2\pi\eta^2} = c_{\rm FT}+\ln(m_s\delta)\,.
    \label{eq:mu0-matching}
\end{equation}
In Sec.~\ref{sec:KR-strings} we also introduced the renormalised tension $\bar{\mu}(\Delta) = \mu_0 + 2\pi\eta^2 \ln\left(\frac{2\Delta}{\delta}\right)$ which goes into the renormalised equation of motion~\eqref{eq:RK-EoM-Renormalised}. Combining this with~\eqref{eq:mu0-matching} we can write the renormalised tension as
\begin{equation}
\frac{\bar{\mu}(\Delta)}{2\pi\eta^2} = c_{\rm FT} + \ln(2m_s\Delta)\,.
\label{eq:mu-Delta-matching}
\end{equation}
We can see that $\bar{\mu}(\Delta)$ is independent of the regularisation parameter $\delta$.

%% If you have bibdatabase file and want bibtex to generate the
%% bibitems, please use
%%
\bibliographystyle{elsarticle-num-names} 
\bibliography{bibliography}

%% else use the following coding to input the bibitems directly in the
%% TeX file.

%%\begin{thebibliography}{00}

%% \bibitem[Author(year) ]{label}
%% For example:

%% \bibitem[Aladro et al.(2015)]{Aladro15} Aladro, R., Martín, S., Riquelme, D., et al. 2015, \aas, 579, A101

%%\end{thebibliography}

\end{document}